\documentclass[a4paper,11pt]{article}
\usepackage[T1]{fontenc}
\usepackage[hmargin=24mm,vmargin=24mm]{geometry}
\usepackage{lmodern,amsmath,amssymb,amsthm,mathtools,microtype,todonotes}
\usepackage{enumitem,xcolor,needspace}
\usepackage[ruled,vlined]{algorithm2e}
\usepackage{hyperref}
\hypersetup{hidelinks,pdftitle={Taylor CSPs are FPT when parameterized by domain size},pdfauthor={Manuel Bodirsky}}
\newtheorem{theorem}{Theorem}[section]
\newtheorem{proposition}[theorem]{Proposition}
\newtheorem{lemma}[theorem]{Lemma}

\theoremstyle{definition}
\newtheorem{definition}[theorem]{Definition}
\newtheorem{example}[theorem]{Example}
\newtheorem{remark}[theorem]{Remark}

\setlist{itemsep=2pt,topsep=4pt,parsep=0pt}
\newcommand{\A}{\mathbf A}

\newcommand{\F}{\mathbb F}

\newcommand{\CSP}{\operatorname{CSP}}
\newcommand{\arxiv}[1]{\href{https://arxiv.org/abs/#1}{arXiv:#1}}
\newcommand{\yes}{\textup{\textsf{Yes}}}
\newcommand{\no}{\textup{\textsf{No}}}

\title{\vspace{-1.85em}Taylor CSPs are FPT\\ when parameterized by domain size}
\author{Manuel Bodirsky\thanks{Funded by the European Union
(ERC Synergy Grant POCOCOP, grant agreement No.~101071674).
The views and opinions expressed are those of the author alone and do
not necessarily reflect those of the European Union or the European
Research Council Executive Agency. Neither the European Union nor the
granting authority can be held responsible for them.}\\[2pt]
\small Institute of Algebra, Technische Universit\"at Dresden, Germany} 
\date{\today}
\begin{document}
\maketitle
\vspace{-2.4em}
\begin{abstract}
We give a deterministic algorithm that finds a homomorphism between
two explicitly given finite relational structures or reports that none
exists, provided the target has a Taylor polymorphism or, equivalently,
a Siggers polymorphism. The polymorphism
need not be idempotent and is not part of the input. For target size $d\geq2$
and combined input length $N$, search takes $\widetilde O(d^{O(d)}N^7)$
bit operations. A polynomial bound in $N$ alone would imply
$\mathrm P=\mathrm{NP}$.

Decision takes $\widetilde O(d^{O(d)}N^6)$ bit operations, even for
multisorted instances of maximum domain size $d$. We combine singleton
tests and arc consistency with a test that compares counts of scattered
subwords modulo primes. The proof uses Zhuk's theorem on the
existence of palette weakly symmetric terms. For each prime $p$ we use Parikh matrices to
reduce the word test to computing the intersection of two subgroups
of a permutation $p$-group.
\end{abstract}

\section{The uniform CSP and Taylor polymorphisms}\label{intro}
The input to the uniform constraint satisfaction problem consists of
two finite structures, the instance $\mathfrak A$ and the template
$\mathfrak B$. A solution is a homomorphism $\mathfrak A\to\mathfrak B$, i.e., a map
from $A$ to $B$ preserving all relations.
For a fixed finite template
$\mathfrak B$ of finite relational signature, $\CSP(\mathfrak B)$ asks
whether a given $\mathfrak A$ admits a homomorphism to $\mathfrak B$.
A $k$-ary \emph{polymorphism} of $\mathfrak B$ is a homomorphism
$t\colon\mathfrak B^k\to\mathfrak B$.
For $k\geq2$, we call $t \colon B^k \to B$ a
\emph{Taylor operation} if for every $i\in\{1,\ldots,k\}$ it satisfies
an identity of the form $t(u_1,\ldots,u_k)\approx t(v_1,\ldots,v_k)$ where
$u_j,v_j\in\{x,y\}$ for all $j$ and $u_i\ne v_i$. This notion goes
back to Taylor~\cite{Taylor}. Note that here
\emph{idempotence}, the identity $t(x,\dots,x)\approx x$, is not part of
the definition.
Bulatov, Jeavons and Krokhin~\cite{JBK} 
(also see~\cite[Theorem 10.6 and Corollary 14.9]{GH}) showed that
$\CSP(\mathfrak B)$ is NP-hard unless $\mathfrak B$ has a Taylor
polymorphism. 

A four-ary operation $s$ is a \emph{Siggers operation} if it
satisfies the identity
\begin{equation}\label{sig}
                      s(a,b,c,a) \approx s(b,a,b,c),
\end{equation}
i.e., $s(a,b,c,a)=s(b,a,b,c)$ holds for all $a,b,c\in B$.
Clearly, every Siggers operation is a Taylor operation. 
It is well-known that a finite structure has a Taylor polymorphism if and only if it has a 4-ary Siggers polymorphism~\cite{KMM} (see also~\cite[Lemma~6.4]{CL}).
Siggers originally discovered a six-ary identity~\cite{Siggers}.
The characterisation via Siggers operations has the advantage that the existence of a Siggers polymorphism is clearly decidable for a given finite structure ${\mathfrak B}$. 

The CSP tractability theorem of Bulatov~\cite{Bul} and
Zhuk~\cite{ZFOCS,ZD} states that
$\CSP({\mathfrak B})$ is in P if ${\mathfrak B}$ has a Taylor (equivalently, a Siggers) polymorphism. 
We prove that such CSPs are fixed-parameter tractable when
both structures are given as input and the parameter is $|B|$.

\begin{theorem}[Uniform search and decision]\label{hom}
Let $\mathfrak A$ and $\mathfrak B$ be finite structures of the same
finite relational signature, with domains and relations listed explicitly.
Let $N$ be their combined bit length and $d:=|B|\geq2$. Suppose that
$\mathfrak B$ has a Siggers polymorphism. There is a deterministic algorithm
which, given only $\mathfrak A$ and $\mathfrak B$, finds a homomorphism
$\mathfrak A\to\mathfrak B$ or reports that none exists in
$\widetilde O(d^{O(d)}N^7)$ bit operations. To decide existence,
$\widetilde O(d^{O(d)}N^6)$ bit operations suffice.
\end{theorem}

Here $\widetilde O$ suppresses factors polynomial in $\log(N)$.
The exponents of $N$ are independent of the signature and the arities.

\subsection{Dependence on the domain size}

We call CSPs whose templates have a Taylor polymorphism
\emph{Taylor CSPs}.
Bulatov~\cite[proof of Theorem~70]{Bul} gives a running time
bound of $O(n^{3k})$ for his algorithm, where $n$ denotes
the instance size and $k$ is the maximum cardinality of an
algebra in the fixed family of algebras under consideration.
The proof of Theorem~1.1 of Zhuk~\cite{U}, together with
his Corollary~5.32 and the construction of Barto, Hadek and
Zhuk~\cite[Definition~3.1]{BHZ}, yields an $N^{O(d)}$-time
decision algorithm even when the template and its signature
vary with the input.
In Theorem~\ref{hom}, the exponent of $N$ is independent of $d$.

It remains open whether Taylor CSPs have a uniform
polynomial-time algorithm in the sense of Chen and
Larose~\cite[Definition~4.1]{CL}, i.e., whether one can
decide the existence of a homomorphism
$\mathfrak A\to\mathfrak B$ in time polynomial in the
combined bit length $N$ of $\mathfrak A$ and $\mathfrak B$.
This question was explicitly posed by
Zhuk~\cite[Section~10.1, Problem~1]{ZD}
in the equivalent formulation using weak near-unanimity
polymorphisms (see~\cite{MarotiMcKenzie} for the idempotent case 
and~\cite[Corollary~14.9 and Section~17, Question~1]{GH}).

For the search problem, a result of Chen and Larose~\cite{CL}
implies that such a running time bound is impossible unless
$\mathrm P=\mathrm{NP}$.

\begin{proposition}[Lower bound for search]\label{lower}
Suppose that, whenever $\mathfrak B$ has a Siggers polymorphism and
$\mathfrak A\to\mathfrak B$, a homomorphism can be found in time
polynomial in the combined input length. Then $\mathrm P=\mathrm{NP}$,
even if the algorithm is required to work only for relations of arity
at most two.
\end{proposition}
\begin{proof}
Chen and Larose~\cite[Theorem~6.2 and Corollary~6.9]{CL} proved
that deciding whether a structure has a Siggers polymorphism is
NP-complete even for relations of arity at most two. They call such a polymorphism
\emph{quasi-Siggers} (and reserve the name Siggers polymorphism for Siggers polymorphisms that are additionally idempotent).
The fourth power $\mathfrak B^4$ is the indicator instance of
order four in the sense of Jeavons, Cohen and Gyssens~\cite[Section~6]{JCG}.
To impose~\eqref{sig}, we use the quotient construction of
Barto, Kozik and Mar\'oti (see~\cite[proof of Lemma~3.8]{CL}).
Let $\theta$ be the least equivalence relation on $B^4$ identifying
$(a,b,c,a)$ with $(b,a,b,c)$ for all $a,b,c\in B$.
Let $q\colon B^4\to A:=B^4/\theta$ be the quotient map.
For each $k$-ary relation symbol $R$ put
$R^{\mathfrak A}
 :=\{(q(u_1),\ldots,q(u_k)):(u_1,\ldots,u_k)\in R^{\mathfrak B^4}\}$.
Thus $f\colon A\to B$ is a homomorphism $\mathfrak A\to\mathfrak B$
if and only if $f\circ q$ is a homomorphism $\mathfrak B^4\to\mathfrak B$.
A map $B^4\to B$ factors through $q$ exactly when it satisfies~\eqref{sig}.
The construction takes polynomial time and preserves the signature.
Run the proposed algorithm for its polynomial time bound and accept
exactly when the output passes a homomorphism check. If $\mathfrak B$ has
a Siggers polymorphism, the promise guarantees success. Otherwise
no output can pass the check.
\end{proof}

The construction from the proof of Proposition~\ref{lower} also lets us check the promise. If $\mathfrak B$
has bit length $L$, the pair above has length $\widetilde O(L^4)$,
since each relation with $t$ tuples contributes at most $t^4$ tuples
of the same arity. The search algorithm of Theorem~\ref{hom} runs
within its time bound even without the promise. We can therefore
decide in $\widetilde O(d^{O(d)}L^{28})$ bit operations whether
$\mathfrak B$ admits a Siggers polymorphism by checking whether
the algorithm returns a homomorphism $f$. If so, $f\circ q$ is such
a polymorphism. Enumerating all $d^{d^4}$ maps $B^4\to B$ is also
fixed-parameter tractable. It gives a smaller exponent of $L$ at
the cost of a much larger dependence on $d$. 
On arbitrary input $(\mathfrak A,\mathfrak B)$ we can thus
either report that $\mathfrak B$ has no Siggers polymorphism or
solve the search problem in $\widetilde O(d^{O(d)}(N^7+L^{28}))$
bit operations.

\subsection{The multisorted finite-domain CSP}\label{multisorted}
The strongest formulation of our result is in the setting of \emph{multisorted (finite-domain) CSPs}, introduced below; this setting is also most convenient in the correctness proof of the algorithm. 
In the multisorted CSP each variable has its own domain.
An \emph{instance} $I$ consists of a finite set $V$ of variables,
a finite domain $D_x$ for each $x\in V$, and a finite set of
\emph{constraints}. Each constraint $C$ consists of a \emph{scope}
$(x_1,\ldots,x_k)$, in which variables may repeat, and a relation
$R_C\subseteq D_{x_1}\times\cdots\times D_{x_k}$ of allowed tuples.
We write $x\in C$ if $x$ occurs in the scope of $C$.
A \emph{solution} is a map $f$ with $f(x)\in D_x$ for every $x$ and
$(f(x_1),\ldots,f(x_k))\in R_C$ for every $C$.

We call $x$ the \emph{sort} of the values in $D_x$. \looseness=-1 An $\ell$-ary
\emph{polymorphism} of $I$ is a family of operations
$f_x\colon D_x^\ell\to D_x$ preserving each $R_C$.
That is, given $\ell$ tuples in $R_C$, applying $f_{x_i}$ to their
$i$-th entries for each $i$ yields a tuple in $R_C$~\cite{BJ}.
The family is Siggers or idempotent if
each member is.

\begin{remark}\label{rem:input}
When measuring the bit-size of an instance, we assume that  
each domain $D_x$ is 
listed separately and all scopes and relations listed explicitly.
However, we allow that several constraints may refer to the same list (this convention makes our algorithmic result stronger). 
\end{remark}

\begin{remark}\label{sorts}
We describe the two translations between the multisorted CSP
and the homomorphism problem. 
The target has domain $\bigsqcup_{x\in V}D_x$ and the source
has domain $V$. For each variable $x$, take a unary relation
interpreted by $D_x$ in the target and by $\{x\}$ in the source.
For each constraint $C$, take a relation interpreted by $R_C$
on the prescribed sorts in the target and by the singleton
containing the scope of $C$ in the source. Homomorphisms from
the source to the target correspond precisely to solutions of $I$.
Every ordinary polymorphism of the target restricts to a
polymorphism of $I$. Conversely, extend $(f_x)_x$ by a fixed value
on tuples involving several sorts. If every $f_x$ satisfies~\eqref{sig},
so does the extension, since both sides involve the same sorts.

To express the classical homomorphism problem
$\mathfrak A\to\mathfrak B$ in this form, take $V:=A$ and $D_x:=B$
for each $x\in A$. For each relation symbol $R$ and each tuple
$a\in R^{\mathfrak A}$ introduce a constraint with scope $a$ and
allowed relation $R^{\mathfrak B}$. The solutions are precisely the
homomorphisms $\mathfrak A\to\mathfrak B$.
Every polymorphism $f\colon\mathfrak B^\ell\to\mathfrak B$ of the
template gives a polymorphism of $I$ by taking $f_x:=f$ for all $x$.
A multisorted polymorphism may use different operations even when all
domains coincide.
\end{remark} 

\begin{theorem}\label{main}
Let $I$ be a multisorted instance with variable set $V$, finite
domains $D_x$ and constraints given by their scopes and relations
$R_C$. Let $N$ be the bit length of $I$ (see Remark~\ref{rem:input}). 
Put
\begin{equation}\label{eq:d}
 d:=\max_{x\in V}|D_x|\geq 2.
\end{equation}
Both algorithms below are deterministic; their time bounds hold even when the respective promises fail. 
\begin{enumerate}
\item \emph{Decision.} If $I$ has a Siggers polymorphism,
one can decide whether $I$ has a solution in $\widetilde O(d^{O(d)}N^6)$ bit
operations. Rejection certifies unsatisfiability even without the promise.
\item \emph{Search.} If $I$ has an idempotent Siggers
polymorphism, one can find a solution or report that none exists in
$\widetilde O(d^{O(d)}N^7)$ bit operations.
\end{enumerate}
\end{theorem}

\begin{remark}[Idempotence in multisorted search]\label{hard}
Every satisfiable multisorted instance $I$ has a Siggers polymorphism. 
Given a solution $f$, use the constant operation with value $f(x)$
on sort $x$. Hence dropping idempotence in Theorem~\ref{main}(2)
would give a polynomial-time algorithm for 3-colourability. Use
the domain $\{1,2,3\}$ at every vertex and impose disequality on each
edge. Run the search algorithm for its time bound at $d=3$ and check
the colouring it returns. This would imply $\mathrm P=\mathrm{NP}$~\cite{GJS}.
\end{remark}

\subsection{Passing to a core}\label{cores}
For ordinary homomorphism search we use a core of the template
$\mathfrak B$. An \emph{endomorphism} is a homomorphism from a structure
to itself. A \emph{retraction} is an endomorphism fixing its image
pointwise. The image of a retraction of minimum image size induces
a \emph{core}. Every endomorphism of the core is an
automorphism~\cite[Proposition~2.7 and Section~5.6]{GH}.

\begin{proof}[Proof of Theorem~\ref{hom} from Theorem~\ref{main}]
If $A$ is empty, check the nullary relations directly.
For decision, form the multisorted instance $I$ of
Section~\ref{multisorted}. Since $I$ inherits a Siggers polymorphism
from $\mathfrak B$, Theorem~\ref{main}(1) applies.

For search, first compute a core $\mathfrak C$ of $\mathfrak B$ by
testing all $d^d$ self-maps and choosing a retraction $e$ of minimum image
size. Checking each map costs $\widetilde O(N^2)$ bit operations by
scanning the relations. Composition with $e$ and with the inclusion
gives $\mathfrak A\to\mathfrak B$ if and only if $\mathfrak A\to\mathfrak C$. 

For a Siggers polymorphism $s$ of $\mathfrak B$, put
$u:=(e\circ s)|_{C^4}$. Its diagonal $g(a):=u(a,a,a,a)$ is an
endomorphism of $\mathfrak C$, hence an automorphism. Thus
$g^{-1}\circ u$ is an idempotent Siggers polymorphism of $\mathfrak C$.
Use $\mathfrak C$ in place of $\mathfrak B$ in the same construction
and apply Theorem~\ref{main}(2). 
A singleton core can be handled directly.
Listing each target relation once gives input length
$\widetilde O(dN)$ in both cases.
\end{proof}

\subsection{The word test and related work}
In joint work with Libor Barto and Michael Kompatscher,
Dmitriy Zhuk~\cite[Section~2.3 and proof of Theorem~A.7]{U}
showed how to construct from solutions of higher-level affine
relaxations a word of values for each variable and a word of
allowed tuples for each constraint.
Our algorithm tests
directly whether words with the following properties exist. We call
this the \emph{word test}.
For a given prime $p$, each word must
have length one modulo $p$. 
For each $x\in C$, projecting the word at $C$ onto any occurrence
of $x$ must give the same counts of short scattered subwords
modulo $p$ as the word at $x$.
The \emph{depth} of the word test is the maximum length of the
subwords whose counts we compare.
Counting single letters gives the usual affine
relaxation over the field $\F_p$ of $p$ elements. 
The next example
explains why the order of the letters matters.

\Needspace{10\baselineskip}
\begin{example}\label{ex:group}
Write the elements of the group of upper unitriangular $3\times3$ matrices
over $\F_2$ as triples, so that
\[
 (a,b,c)(a',b',c')=(a+a',b+b',c+c'+ab').
\]
The last coordinate of a product is $\sum_i c_i+\sum_{i<j}a_i b_j$.
Thus $u:=(1,0,0)$ and $v:=(0,1,0)$ satisfy $uv\ne vu$. To determine
a product it suffices to know the parities of the letter counts and
the counts of ordered pairs in positions $i<j$.
\end{example}

The group in Example~\ref{ex:group} is the dihedral group $D_4$ of order eight.
Zhuk~\cite{Z} proved that
the singleton version of the combined basic linear programming and
affine integer programming relaxation (BLP+AIP)~\cite{BGWZ} solves the tractable
cases on domains of size at most seven. He also proved that it fails
on the eight-element example proposed by Kompatscher, with constraints
given by cosets of subgroups of powers of this group.
Barto, Hadek and Zhuk~\cite[Sections~1.4--1.5]{BHZ} solved that example
at the second level of the affine relaxation over $\F_2$.

More generally, Zhuk~\cite[Theorem~1.1]{U} proved that for a fixed
$d$-element template with a Siggers polymorphism, singleton tests with
arc consistency and level $r:=\lfloor d/2\rfloor$ of the affine
relaxations over all prime fields of characteristic at most $d$ suffice.
To obtain a solution, Zhuk applies a palette weakly
$(\mathbb Z_{P_d},r)$-symmetric polymorphism to the words for each variable, 
where $P_d$ is the product of the primes at most $d$~\cite[Theorems~A.7--A.9]{U}.
The words form the blocks of the input to the polymorphism.
If every letter occurring in the input has a constant block of its own,
the output depends only on the set of letters in each block and the
counts modulo $P_d$ of scattered subwords of length at most $r$ in
that block.

Let $M$ consist of the variables and constraints of $I$.
The level-$r$ construction of Barto, Hadek and
Zhuk~\cite[Definition~3.1]{BHZ} introduces one variable for each
tuple in $M^r$. Its domain is the product of the corresponding $r$
variable domains or constraint relations. With explicit lists, the
linear systems over $\F_p$ have size $N^{O(r)}$. Gaussian elimination
in the polynomially many singleton tests gives the $N^{O(d)}$ bound. 

We use word tests of depth $\lfloor d/2\rfloor$ for all
primes $p\leq d$. Fix such a prime $p$, a constraint $C$ and
$x\in C$. Project the word at $C$ onto one occurrence of $x$. For each
$j\leq\lfloor d/2\rfloor$ and each $U\in D_x^j$, the numbers of
scattered occurrences of $U$ in this projection and in the word at
$x$ must agree modulo $p$. This gives at most $|D_x|^j\leq d^j$
congruences at length $j$, regardless of the arity of $C$.

We record these counts in Parikh matrices induced by words~\cite{MSSY,Serbanuta}.
Concatenation of words corresponds to matrix multiplication.
In Section~\ref{groupsec} we use the action of these matrices on
vectors to reduce the word test to subgroup intersection in a
permutation $p$-group. We can then apply the algorithm of Luks,
R\'ak\'oczi and Wright~\cite[Sections~7--8]{LRW}.

\section{The algorithm}\label{algorithm}
Let $I$ be a multisorted instance as in Theorem~\ref{main},
with maximum domain size $d$.
As a first step, remove repeated occurrences of variables from
the scopes. For each constraint, discard tuples that disagree at two
occurrences of the same variable and delete the redundant coordinates.
This preserves all solutions and all polymorphisms of $I$. 

For $a\in R_C$ and $x\in C$, write $a(x)$ for the entry of $a$
at the unique occurrence of $x$.

\subsection{Arc consistency}

Start with nonempty lists $L(x)\subseteq D_x$. Initialize $B_x:=L(x)$
and let $B_C$ consist of all $a\in R_C$ with $a(x)\in B_x$ for every
$x\in C$. We say that $a\in B_C$ \emph{supports} $b\in B_x$ at $C$
if $x\in C$ and $a(x)=b$. To enforce \emph{arc consistency}, remove $b\in B_x$ if
some constraint $C$ with $x\in C$ has no tuple supporting $b$.
Remove all tuples using deleted values and iterate to a fixed point.
Fail if any set becomes empty. Otherwise every projection
\[
             \pi_{Cx}\colon B_C\to B_x,\qquad a\mapsto a(x)
\]
is surjective. We use $v$ for a variable or constraint and $B_v$ for its set.

\subsection{Word tests}
For a finite alphabet $X$ write $X^*$ for the set of all finite words
over $X$, including the empty word $\varepsilon$, and $X^k$ for those of length $k$.
Write $|W|$ for the length of $W$ and $W^j$ for $j$ copies of $W$ concatenated.
For $U,W\in X^*$, the number $\binom{W}{U}$ of occurrences of $U$
as a \emph{scattered subword} of $W$ counts the strictly increasing
sequences of positions in $W$ spelling $U$.
For instance $\binom{aba}{a}=2$ and $\binom{aba}{aa}=1$.
For a prime $p$ and $r\geq1$, write $W\equiv_{p,r}W'$ if
\[
       \binom{W}{U}\equiv\binom{W'}{U}\pmod p
       \qquad\text{for every }U\in X^*\text{ with }|U|\leq r .
\]
These counts are classical~\cite{Eilenberg,Pin,Lothaire}.
Th\'erien~\cite{Therien} used modular counts of scattered
subwords to characterize the languages recognized by finite
nilpotent groups. 

\begin{definition}[Word test at depth $r$]\label{test}
Extend $\pi_{Cx}$ to words by applying it letter by letter.
Given a prime $p$ and an integer $r\geq1$, we ask for a word
$W_v\in B_v^*$ at each variable and constraint $v$ such that
\begin{equation}\label{words}
  |W_v|\equiv 1\pmod p\quad\text{for all }v,\qquad
  \pi_{Cx}(W_C)\equiv_{p,r} W_x\quad\text{for all }C\text{ and }x\in C .
\end{equation}
\end{definition}

The depth $r$ bounds the length of the subwords we count.
The words $W_v$ themselves may be arbitrarily long.

At depth $r=1$ we compare only the counts of individual letters.
Write $\lambda_v(a)\in\F_p$ for the number of occurrences of $a$
in $W_v$ modulo $p$. The test is then precisely the affine relaxation
over $\F_p$ on the remaining sets. For each $v$ the multiplicities
$\lambda_v(a)$ sum to one, and for each constraint $C$ we require
\begin{equation}\label{marginal}
 \lambda_x(b)=\sum_{\substack{a\in B_C\\a(x)=b}}\lambda_C(a)
                    \qquad (x\in C,\ b\in B_x).
\end{equation}
Conversely, represent field elements by multiplicities in
$\{0,\ldots,p-1\}$ and list the letters in any order.

\subsection{Choosing the depth}\label{choice}
For every prime $p\leq d$ we use the depth given by
Zhuk~\cite[Corollary~5.32]{U}, namely
\begin{equation}\label{depth}
                        r:=\lfloor d/2\rfloor .
\end{equation}

The next example shows that the word test can succeed at depth one and fail at depth two.

\begin{example}\label{four}
Consider two constraints on $x,y,z$ over $\mathbb Z/4\mathbb Z$,
one requiring $x+y+z=0$, the other $x+y+z=2$. With full lists $B_u:=\mathbb Z/4\mathbb Z$ for $u\in\{x,y,z\}$,
arc consistency removes nothing and the depth-one test for $p=2$ succeeds.
Use the word $0$ at each variable, the single tuple $(0,0,0)$ at the
first constraint and the word
\[
                        (1,1,0)\ (1,0,1)\ (0,1,1)
\]
at the second constraint. Projecting the three tuples onto any
variable gives one zero and two ones, as required modulo two.
The depth-one test also succeeds for $p=3$. Take the word
$0123$ at each variable and list all sixteen allowed tuples once at
each constraint. Each value occurs four times in each column, and
$4\equiv16\equiv1\pmod3$.

For $p=2$ the test fails at depth two. Indeed, if $a$ occurs $m$
times in a word, the counts of $a$ and $aa$ are $m$ and $\binom m2$.
Their parities determine $m$ modulo four, since
$\binom m2\equiv\lfloor m/2\rfloor\pmod2$. Thus the two words of
tuples would have the same column sums modulo four by~\eqref{words}.
But the sum of all entries is zero for the first word and two for
the second, since both words have odd length.

Fixing $x=a$ already makes the depth-one test for $p=2$ fail.
Indeed, for each $c\in\mathbb Z/4\mathbb Z$, the two constraints give
$\lambda_y(c)=\lambda_z(-a-c)=\lambda_y(c+2)$ by~\eqref{marginal}.
Hence $\sum_c\lambda_y(c)=0$ in $\F_2$, a contradiction.
\end{example}

\subsection{Singleton tests}
Before running either algorithm, reject if a domain or a relation
$R_C$ is empty. Discard all remaining constraints of arity zero,
since every assignment satisfies them.

A \emph{peek} at $(x,b)$ with $b\in L(x)$ temporarily replaces
$L(x)$ by $\{b\}$, as in peek arc consistency~\cite[Section~1]{BC}.
It passes if arc consistency succeeds and the resulting sets $B_v$
pass the word test at depth $r$ from~\eqref{depth} for each prime $p\leq d$.
The words may depend on $p$.

In each round, test all pairs $(x,b)$ before deleting $b$ from $L(x)$
for every failed peek, as in the singleton procedure~\cite{DB,CDG,Z}.
See Figure~\ref{alg}.
Figure~\ref{find} fixes the variables in input order. If no value works, \textsc{Find} returns \textsf{Failure}.
This can only happen outside the search promise. 

\begingroup
\setlength{\intextsep}{6pt}
\setlength{\abovecaptionskip}{5pt}
\SetAlFnt{\small}
\begin{figure}[!t]
\centering
\begin{minipage}{.98\linewidth}
\begin{algorithm}[H]
\DontPrintSemicolon
\SetKwFunction{Decide}{Decide}
\SetKwProg{Proc}{Procedure}{}{}
\Proc{\Decide{$I$}}{
  $d\gets\max_x|D_x|$, \quad $r\gets\lfloor d/2\rfloor$\;
  Set $L(x)\gets D_x$ for every variable $x$\;
  \Repeat{$F=\varnothing$}{
    $F\gets\varnothing$\;
    \ForEach{$x$ and $b\in L(x)$}{
      Enforce arc consistency on a copy of $L$ with $L(x)=\{b\}$\;
      \eIf{some set becomes empty}{
        Add $(x,b)$ to $F$\;
      }{
        \If{the sets $B_v$ fail the depth-$r$ word test for some prime $p\leq d$}{
          Add $(x,b)$ to $F$\;
        }
      }
    }
    Delete $b$ from $L(x)$ for every $(x,b)\in F$\;
    \lIf{some list is empty}{\Return \no}
  }
  \Return \yes\;
}
\end{algorithm}
\end{minipage}
\caption{Decision after the initial checks.}
\label{alg}
\end{figure}
\begin{figure}[!t]
\centering
\begin{minipage}{.98\linewidth}
\begin{algorithm}[H]
\DontPrintSemicolon
\SetKwFunction{Decide}{Decide}
\SetKwFunction{Find}{Find}
\SetKwProg{Proc}{Procedure}{}{}
\Proc{\Find{$I$}}{
  \lIf{\Decide{$I$} returns \no}{\Return \no}
  \ForEach{variable $x$ in input order}{
    \ForEach{$b\in D_x$ in input order}{
      Form $I'$ by adding the unary constraint $x=b$ to $I$\;
      \If{\Decide{$I'$} returns \yes}{
        $f(x)\gets b$, \quad $I\gets I'$\;
        \textbf{break}\;
      }
    }
    \lIf{no value was accepted for $x$}{\Return \textsf{Failure}}
  }
  \Return $f$\;
}
\end{algorithm}
\end{minipage}
\caption{\texorpdfstring{Search for multisorted instances with an idempotent Siggers polymorphism.}{Search for multisorted instances with an idempotent Siggers polymorphism.}}
\label{find}
\end{figure}
\endgroup

\begin{lemma}[Soundness of rejection]\label{sound}
Let $f$ be a solution of $I$. After every round of
\textup{\textsc{Decide}}$(I)$ in Figure~\ref{alg}, $f(x)\in L(x)$ for every
$x\in V$. In particular, rejection implies that $I$ has no solution,
even without the promise of a Siggers polymorphism.
\end{lemma}
\begin{proof}
Initially $f(x)\in L(x)$ for all $x$. Suppose this holds at the start
of a round. During the peek
at $(x,f(x))$, the tuple specified by $f$ at each constraint supports
all its entries. Hence, all these values and
tuples survive arc consistency. As one-letter words they satisfy
\eqref{words} for every prime and depth. The claim follows by induction
over the rounds.
\end{proof}

\section{From singleton tests to a solution}\label{palette}
In the last round of an accepting run of \textsc{Decide}, every
peek $(x,b)$ with $b\in L(x)$ passes. For each peek we combine the
words for the different primes into one word $U_v$ per variable or
constraint $v$. We choose the same length $k$ for every word across
all peeks. In the peek at $(x,b)$ we then have $U_x=b^k$. This supplies
the constant blocks needed to apply Zhuk's theorem (Theorem~\ref{thm:zhuk}).

\subsection{Parikh matrices}\label{parikh}
To compute the subword counts of a concatenation we use the Parikh
matrix induced by a word~\cite{Serbanuta}, with entries reduced
modulo $p$. Fix a prime $p\leq d$, a nonempty finite alphabet $B$ and letters
$u_1,\ldots,u_r\in B$. Put $U:=u_1\cdots u_r$. For $W\in B^*$ let $M_U(W)$ be the upper
triangular matrix over $\F_p$ with entries
\[
  M_U(W)_{ij}:=\binom{W}{u_{i+1}\cdots u_j}\bmod p
  \qquad(0\leq i\leq j\leq r).
\]
The diagonal entries are one since the empty word occurs once.
For example, let $U:=ab$ with $a\ne b$. The entries above the diagonal
count the occurrences of $a$, $ab$ and $b$, respectively. Thus
\[
 M_{ab}(aba)=
 \begin{pmatrix}
 1&2&1\\0&1&1\\0&0&1
 \end{pmatrix}\pmod p.
\]

Each occurrence of $u_{i+1}\cdots u_j$ in $VW$ splits uniquely
into an occurrence of $u_{i+1}\cdots u_h$ in $V$ and one of
$u_{h+1}\cdots u_j$ in $W$, for some $i\leq h\leq j$. Summing
over $h$ gives the matrix product
\[
                       M_U(VW)=M_U(V)M_U(W).
\]
Put
\[
g_{p,r}(W):=(M_U(W))_{U\in B^r}
\qquad\text{and}\qquad
G_{p,r}(B):=\{g_{p,r}(W)\mid W\in B^*\}.
\]
Every word of length at most
$r$ is a prefix of some $U\in B^r$, so its count occurs in the
first row of $M_U(W)$. Hence
\begin{equation}\label{matrix-test}
 W\equiv_{p,r}W'\quad\Longleftrightarrow\quad
 g_{p,r}(W)=g_{p,r}(W').
\end{equation}

We claim that $G_{p,r}(B)$ is a finite $p$-group under componentwise
matrix multiplication. The upper triangular matrices of size $r+1$
with ones on the diagonal form a group $P$ of order
$p^{\binom{r+1}{2}}$. The set $G_{p,r}(B)$ contains the identity
$g_{p,r}(\varepsilon)$ and is closed under multiplication. Since
inverses in a finite group are positive powers, $G_{p,r}(B)$ is a
subgroup of $P^{B^r}$. The elements $g_{p,r}(b)$ for $b\in B$
generate $G_{p,r}(B)$.

\subsection{Combining words for different primes}\label{combine}
We adapt the arguments in the proofs of Corollary~A.6 and
Theorems~A.7--A.9 of~\cite{U} to combine the words obtained
for the different primes. We show that the resulting words
$U_v$ can all be chosen to have the same length $k$,
independently of the variable or constraint $v$ and of the
peek in the last round.

For now, let $r\geq1$ be any depth. 
Let $Q_p$ be the smallest power of $p$ strictly greater than $r$.
Every Parikh matrix $M_U(W)$ can be written as $\mathrm{Id}+T$,
where $T$ is a strictly upper triangular $(r+1)\times(r+1)$
matrix over $\F_p$. Since $T^{r+1}=0$, we have in characteristic $p$
\[
 M_U(W)^{Q_p}=(\mathrm{Id}+T)^{Q_p}
             =\mathrm{Id}+T^{Q_p}=\mathrm{Id}.
\]
Thus $g_{p,r}(W^a)$ depends only on $a\bmod Q_p$.

Let $X,Y$ be finite alphabets and let $f\colon X\to Y$ be any map.
Extend $f$ to words by applying it letter by letter. For $W\in X^*$
and $U\in Y^j$ we have
\[
 \binom{f(W)}{U}=
 \sum_{\substack{V\in X^j\\f(V)=U}}\binom{W}{V}.
\]
Hence $W\equiv_{p,r}W'$ implies $f(W)\equiv_{p,r}f(W')$.

To see what this implies for the lengths of $W$ and $W'$, map
every letter to the same letter $c$. 
The matrix $M_{c^r}(c)$ is $\mathrm{Id}+T$ with ones on the first
superdiagonal of $T$ and zeros elsewhere.
The matrix $M_{c^r}(c)$ has order exactly $Q_p$: its order divides $Q_p$, which is a power of $p$, but $Q_p/p\leq r$ gives $(\mathrm{Id}+T)^{Q_p/p}=\mathrm{Id}+T^{Q_p/p}\ne\mathrm{Id}$.
Consequently,
\begin{equation}\label{length-mod}
 W\equiv_{p,r}W'\quad\Longrightarrow\quad
 M_{c^r}(c)^{|W|}=M_{c^r}(c)^{|W'|}
 \quad\Longrightarrow\quad |W|\equiv |W'|\pmod{Q_p}.
\end{equation}
We now take $r=\lfloor d/2\rfloor$ as in~\eqref{depth}. 
Put $Q:=\prod_{p\leq d}Q_p$, where the product runs over primes.
For $b\geq1$ write $W\sim_b W'$ if $W,W'$ have equal lengths,
contain the same set of letters and satisfy
$W\equiv_{p,\lfloor b/2\rfloor}W'$ for every prime $p\leq b$.
Any map on letters preserves $\sim_b$.

\begin{lemma}[One word per variable and constraint]\label{padding}
Suppose all the sets $B_v$ are nonempty, every projection
$\pi_{Cx}\colon B_C\to B_x$ is surjective,
and the word test at depth $r$ succeeds for every prime $p\leq d$.
For every sufficiently large $k\equiv1\bmod Q$ there are words
$U_v\in B_v^k$ containing all of $B_v$ such that
\[
           \pi_{Cx}(U_C)\sim_d U_x\qquad\text{for every }C
                    \text{ and every }x\in C.
\]
\end{lemma}
\begin{proof}
For each prime $p\leq d$ choose words $W_{p,v}$ satisfying
\eqref{words} at depth $r$. Since $|W_{p,v}|\equiv1\bmod p$,
the Chinese remainder theorem gives a unique $a_{p,v}\in\{1,\ldots,Q\}$
satisfying
\[
 a_{p,v}|W_{p,v}|\equiv1\pmod{Q_p},\qquad
 a_{p,v}\equiv0\pmod{Q_q}\quad(q\leq d\text{ prime},\ q\ne p).
\]
At $v$ concatenate the words $W_{p,v}^{a_{p,v}}$ in increasing order
of $p$. The resulting length is one modulo every $Q_p$, hence one
modulo $Q$.

For $x\in C$, \eqref{words} and~\eqref{length-mod} give
$|W_{p,C}|\equiv |W_{p,x}|\pmod{Q_p}$, so $a_{p,C}=a_{p,x}$ by
uniqueness. After projection onto $x$ the two $p$-factors thus have
the same image under $g_{p,r}$. Every other factor maps to the
identity since $Q_p\mid a_{q,v}$ for $q\ne p$.

Finally, as in the proof of Theorem~A.8 of~\cite{U},
append $Q$ copies of every letter of $B_v$ to the word
constructed for $v$.
For any sufficiently large $k\equiv1\bmod Q$ we can reach length $k$
by appending blocks of $Q$ copies of an arbitrary letter of $B_v$.
Call the final word $U_v$. Each appended block gives the identity
under every $g_{p,r}$, also after projection. The letters in
$\pi_{Cx}(U_C)$ form the set $\pi_{Cx}(B_C)=B_x$, exactly the set
of letters in $U_x$.
\end{proof}

The algorithm never constructs the padded words. 

\subsection{Palette symmetry}\label{paletteterms}
To obtain a value in $D_x$ from the words at $x$, we apply
an operation $h_x$ with one block of $k$ arguments for each peek of
the last round. We need the family $(h_x)_x$ to be a polymorphism
of $I$. We also require that replacing the blocks by $\sim_d$-equivalent
blocks leaves the value of $h_x$ unchanged whenever, in both input
tuples, every value that occurs has a constant block of its own.

A \emph{term} is built from variables by applying the basic operations of
an algebra. An algebra is \emph{idempotent}
if all its basic operations are idempotent. 
We call a finite idempotent
algebra \emph{Taylor} if it has a term satisfying 
the Siggers identity~\eqref{sig}.
Write a tuple in $A^{mk}$ as $m$ consecutive blocks
$U_1,\ldots,U_m\in A^k$. The tuple is a \emph{palette tuple}
if for every letter $a$ occurring in any block there is a block
$U_j=a^k$~\cite{Z}.
For example, $(aa,ab,bb)$ is a palette tuple with three blocks of
length two, whereas $(aa,ab,aa)$ lacks a constant block for $b$.

Let $P_b$ be the product of the primes at most $b$, with $P_1:=1$.
If $U\sim_b V$, the relevant counts agree modulo each prime
$p\leq b$, hence modulo $P_b$. Since the sets of letters also agree,
$U$ and $V$ are weakly $(\mathbb Z_{P_b},\lfloor b/2\rfloor)$-equivalent
in Zhuk's sense~\cite[Lemma~5.1(4)]{U}. 
Call $f\colon A^{mk}\to A$ \emph{palette $\sim_b$-symmetric on $m$
blocks of length $k$} if
\[
 f(U_1,\ldots,U_m)=f(V_1,\ldots,V_m)
\]
whenever both tuples are palette tuples and $U_i\sim_b V_i$ for every $i$.
Zhuk's theorem on palette weakly symmetric terms gives
the following.

\begin{theorem}[Zhuk {\cite[Corollary~5.32]{U}}]\label{thm:zhuk}
Let $\A_1,\ldots,\A_s$ be finite idempotent Taylor algebras of
the same signature, let $b:=\max_i |A_i|$ and let $P_b$ be the product
of all primes at most $b$. For all $m,n\geq1$ these algebras
have a common term whose operation on each algebra is palette
$\sim_b$-symmetric on $m$ blocks of length $nP_b+1$.
\end{theorem}

The Siggers polymorphism of our instance $I$ need not be idempotent.
To meet the idempotence hypothesis of Zhuk's theorem, we first pass
to a core.

\begin{lemma}\label{palettepoly}
Let $I$ be a multisorted instance with nonempty domains of
maximum size $d\geq2$. Suppose $I$ has a Siggers polymorphism.
For all $m,k\geq1$ with $k\equiv1\bmod p$ for every prime $p\leq d$,
the instance $I$ has an $mk$-ary polymorphism $(h_x)_x$ such that
each $h_x$ is palette $\sim_d$-symmetric on $m$ blocks of length $k$.
\end{lemma}
\begin{proof}
We follow the argument preceding Corollary~2.13 in~\cite{U}.
By Remark~\ref{sorts}, the template on the disjoint union of the
$D_x$ has a Siggers polymorphism. Let $e$ be a retraction of
this template onto a core. By Section~\ref{cores}, the core has an
idempotent Siggers polymorphism $s$. Since the sorts are unary
relations, $s$ restricts to an operation $s_x$ on each $e(D_x)$.

The algebras $(e(D_x);s_x)$ are idempotent and Taylor.
Put $b:=\max_x |e(D_x)|\leq d$. If $k=1$ or $b=1$, a projection is
palette $\sim_d$-symmetric in all these algebras. Otherwise,
$P_b$ divides $k-1$, so Theorem~\ref{thm:zhuk} with $n:=(k-1)/P_b$ 
gives a common palette $\sim_b$-symmetric term on $m$ blocks of
length $k$. Since $b\leq d$ and $\lfloor b/2\rfloor\leq r$, we have that 
$U\sim_d V$ implies $U\sim_b V$. Thus, the term is also palette
$\sim_d$-symmetric.

In either case the common term preserves the restriction of
each $R_C$ to the core, since $s$ does.
Precomposing each argument on sort $x$ with $e|_{D_x}$ therefore
gives a polymorphism $(h_x)_x$ of $I$. Each $h_x$ has the required
symmetry, since maps on letters preserve the palette condition
and $\sim_d$.
\end{proof}

\Needspace{12\baselineskip}
\subsection{Constructing a solution}
\label{correct}
We construct a solution from the words obtained in the last round
of peeks. We use the words for the variables to define an assignment
and the words for the constraints to prove that the assignment is
a solution.

\begin{proof}[Correctness of the algorithms in Figures~\ref{alg} and~\ref{find}]
By Lemma~\ref{sound}, rejection certifies unsatisfiability. Suppose
\textsc{Decide} accepts and $I$ has a Siggers polymorphism.
Let $(x_1,b_1),\ldots,(x_m,b_m)$ be the peeks of the last round.
For $1\leq i\leq m$ and each variable or constraint $v$,
let $B_{i,v}$ be the set $B_v$ after arc consistency in peek $i$.
Choose $k\equiv1\bmod Q$ large enough for Lemma~\ref{padding} to
apply to all $m$ peeks. For each $i$ fix a family of words
$U_{i,v}\in B_{i,v}^k$ as in that lemma.
Since $k\equiv 1\bmod p$ for every prime $p\leq d$, we may take
$(h_x)_x$ as in Lemma~\ref{palettepoly}. Set
\[
  f(x):=h_x(U_{1,x},\ldots,U_{m,x}).
\]
If $b$ occurs in $U_{i,x}$, then
$b\in B_{i,x}\subseteq L(x)$. Thus some peek $j$ tests $(x,b)$.
Since $B_{j,x}=\{b\}$, block $U_{j,x}$ equals $b^k$.
This proves the palette condition at $x$.

Fix a constraint $C$. By Lemma~\ref{padding}, for every $x\in C$ we have
\[
 \pi_{Cx}(U_{i,C})\sim_d U_{i,x}\qquad (1\leq i\leq m).
\]
Each projected block contains exactly the letters of $U_{i,x}$.
In particular, if $U_{i,x}=b^k$, then $\pi_{Cx}(U_{i,C})=b^k$.
Thus the projected blocks also form a palette tuple.

Apply $(h_x)_x$ to the $mk$ tuples in
$U_{1,C}\cdots U_{m,C}$. The resulting tuple belongs to $R_C$.
By palette $\sim_d$-symmetry its entry at each $x\in C$ is
$f(x)$. Thus $f$ satisfies $C$. 

For \textsc{Find}, the idempotent Siggers polymorphism of $I$
preserves every added unary constraint $x=b$. Thus every call of
\textsc{Decide} is correct. After the initial acceptance and after
each accepted choice, some solution extends all choices made so far.
It supplies a value at the next variable, so \textsc{Find} never
returns \textsf{Failure} and the final map is a solution. 
\end{proof}

\section{The word test via subgroup intersection}\label{groupsec}
To implement the word test we use Parikh matrices to compute
generators of the intersection of two permutation groups. For fixed
$d$ their common degree is $O(N)$. We need no bound on the lengths
of the words in~\eqref{words}. 

Fix a prime $p\leq d$ and suppose that arc consistency in a peek
leaves all sets $B_v$ nonempty.
Let $\mathcal C$ be the set of constraints.
The \emph{incidence graph} has vertex set $V\sqcup\mathcal C$ and
edge set $E:=\{(C,x):C\in\mathcal C,\ x\in C\}$.
The word test can be performed independently on each connected
component. For an isolated variable $x$, any one-letter word
over $B_x$ suffices. We therefore work with one component containing
an edge, writing $V,\mathcal C,E$ for its variables, constraints and
edges. The parameters $d$ and $N$ still refer to the full input.

\subsection{The two subgroups}\label{group-reduction}
Write $W_C=a_1\cdots a_\ell$, where each $a_i\in B_C$ is an allowed tuple in $R_C$. 
View $W_C$ as a table whose $i$-th
row is $a_i$ and whose columns are indexed by the variables in $C$.
The column for $x$ is precisely $\pi_{Cx}(W_C)$.
By~\eqref{words}, the $x$-columns at all constraints containing
$x$ must be $\equiv_{p,r}$-equivalent to $W_x$. For each variable $x$ we use the notation of Section~\ref{parikh}
with alphabet $B_x$. Write 
\[
 \begin{aligned}
  g_x(W)&:=g_{p,r}(W)=(M_U(W))_{U\in B_x^r}
                &&(W\in B_x^*),\\
  G_x&:=G_{p,r}(B_x)=\{g_x(W)\mid W\in B_x^*\}.
 \end{aligned}
\]
Recall that $G_x$ is a finite $p$-group under componentwise
matrix multiplication. Put $G:=\prod_{(C,x)\in E}G_x$.
We define two subsets of $G$, one from words of tuples at the
constraints and the other from words of values at the variables. 
\begin{equation}\label{edge-words}
\begin{aligned}
 H&:=\bigl\{(g_x(\pi_{Cx}(W_C)))_{(C,x)\in E}
                \mid W_C\in B_C^*\text{ for each }C\in\mathcal C\bigr\},\\
 D&:=\bigl\{(g_x(W_x))_{(C,x)\in E}
                \mid W_x\in B_x^*\text{ for each }x\in V\bigr\}.
\end{aligned}
\end{equation}
Equivalently,
\[
D=\bigl\{z\in G\mid z_{C,x}=z_{C',x}
\text{ whenever }(C,x),(C',x)\in E\bigr\}.
\]
Hence \(D\) is a subgroup of \(G\).
The set $H$ contains the identity and is closed
under multiplication, so it too is a subgroup of
the finite group $G$. By~\eqref{matrix-test}, the chosen words satisfy
the projection conditions in~\eqref{words} exactly when the two
tuples in~\eqref{edge-words} coincide.

For $z=(z_{C,x})_{(C,x)\in E}\in H\cap D$, choose words giving
$z$ in both lines of~\eqref{edge-words}. Since $r\geq1$, $z_{C,x}$
determines the letter counts modulo $p$ in both $\pi_{Cx}(W_C)$ and
$W_x$. Summing these counts gives $|W_C|\equiv |W_x|\pmod p$.
By connectedness all lengths have the same residue $\chi(z)$.
Since concatenation adds lengths, $\chi \colon H\cap D\to(\F_p,+)$
is a homomorphism.

\begin{lemma}\label{group-test}
Let $S$ generate $H\cap D$. The word test succeeds if and only if
$\chi(z)\ne0$ for some $z\in S$. 
\end{lemma}
\begin{proof}
Words satisfying~\eqref{words} give an element $y\in H\cap D$
with $\chi(y)=1$. Hence $\chi$ cannot vanish on all of $S$.
Conversely, if $\chi(z)\ne0$ for some $z\in S$, choose
$a\in\{1,\ldots,p-1\}$ with $a\chi(z)=1$ in $\F_p$. Then
$\chi(z^a)=1$, so the words giving $z^a$ in~\eqref{edge-words}
satisfy~\eqref{words}.
\end{proof}

At depth one, $H$ and $D$ are vector spaces over $\F_p$ and we
recover the affine relaxation described in Section~\ref{algorithm}.
For the more general problem of intersecting cosets of subgroups
given by generators, see Feder~\cite[Theorem~4]{Feder}.

\subsection{Permutation representation and running time}\label{implementation}
We first represent $G$ faithfully by permutations. For each
$(C,x)\in E$ and $U\in B_x^r$ take a separate copy of the set
\[
  \Omega:=\{v\in\F_p^{r+1}:v_r=1\},
\]
with coordinates numbered from $0$ to $r$. For $z\in G$, write
$z_{C,x}=(A_{C,x,U})_{U\in B_x^r}$. On the disjoint union of the
copies, $z$ sends $(C,x,U,v)$ to $(C,x,U,A_{C,x,U}v)$.
Each matrix preserves the last coordinate. The action is faithful
because $\Omega$ spans $\F_p^{r+1}$, containing $e_r$ and
$e_i+e_r$ for $0\leq i<r$, where $e_0,\ldots,e_r$ are the standard
basis vectors. The number of points is
\begin{equation}\label{degree}
s:=p^r\sum_{(C,x)\in E}|B_x|^r\leq d^{O(d)}|E|,
\end{equation}
since $p,|B_x|\leq d$ and $r=\lfloor d/2\rfloor$.

\begin{lemma}\label{word-time}
Given the sets $B_v$ after arc consistency, the word test for a single
prime $p\leq d$ at depth $\lfloor d/2\rfloor$ can be decided in
$\widetilde O(d^{O(d)}N^4)$ bit operations.
\end{lemma}
\begin{proof}
For each $C$ and $a\in B_C$, take the element of $H$ with
entry $g_x(a(x))$ on every edge $(C,x)$ incident with $C$ and the
identity elsewhere. For each $x$ and $b\in B_x$, take the element of
$D$ with entry $g_x(b)$ on every edge $(C,x)$ incident with $x$ and
the identity elsewhere. These lists generate $H$ and $D$, respectively,
since every word is a concatenation of letters. 

There are $m:=\sum_C|B_C|+\sum_x|B_x|\leq N^2+N$ generators,
since there are at most $N$ constraints with at most $N$ tuples each.
For each generator 
we compute the permutation by listing the images of all $s$ points.
Each matrix is either the identity or $M_U(b)$ for a single letter
$b$. For $U=u_1\cdots u_r$, the latter matrix adds $v_i$ to
$v_{i-1}$ whenever $u_i=b$, using the original entries of $v$.
Forming all $m$ permutations thus takes
$\widetilde O(d^{O(1)}ms)$ bit operations.

We count word operations on a random access machine with
constant-time access to permutation entries.
For each of $H$ and $D$ we compute a generating set of size at
most $s-1$ by applying Jerrum's sifting procedure once to
each generator~\cite{Jerrum}. By the bound recorded by 
Gugisch~\cite[Section~3.2, pp.~59--60]{Gugisch}, this
takes $O(ms^2+s^4)$ word operations for both groups together.

Since $G$ is a $p$-group, so is $\langle H,D\rangle$. We can
therefore compute a generating set $S$ of $H\cap D$ in $O(s^4)$ word
operations, including preprocessing, by the algorithm of Luks,
R\'ak\'oczi and Wright~\cite[Sections~7 and~8, Figure~6]{LRW}.

Fix $(C,x)\in E$. For $z\in S$ and $b\in B_x$, coordinate $r-1$
of $A_{C,x,b^r}e_r$ is $\binom{W_x}{b}\bmod p$ whenever
$g_x(W_x)=z_{C,x}$. Since $e_r\in\Omega$, a single permutation
lookup gives this entry of the last column. Summing over $b\in B_x$
gives $\chi(z)$. Since the algorithm outputs $S$ explicitly,
$|S|=O(s^4)$. Thus the check in Lemma~\ref{group-test} takes
$O(d|S|)=O(ds^4)$ word operations.

Indices, addresses and residues use $O(\log(ms))$ bits, so each
word operation costs $(\log(ms))^{O(1)}$ bit operations on a
logarithmic-cost RAM. By~\eqref{degree}, $s\leq d^{O(d)}|E|$ and
$|E|\leq N$. Hence $\log(ms)=O(\log N+d\log d)$ and
\[
 ms^2+ds^4\leq d^{O(d)}\bigl(N^2|E|^2+|E|^4\bigr)
            \leq d^{O(d)}N^3|E|.
\]
Summing over the components gives the claim since their edge counts
sum to at most $N$, even with shared tables.
\end{proof}

\begin{proposition}\label{peek-time}
A single peek, including arc consistency and the word tests for all
primes $p\leq d$, takes $\widetilde O(d^{O(d)}N^4)$ bit operations.
\end{proposition}
\begin{proof}
Let $k_C$ denote the length of the scope of $C$ in the input, counting
repetitions. Since $\sum_C k_C\leq N$ and $|R_C|\leq N$, we have
$\sum_C k_C|R_C|\leq N^2$. Thus we can remove repeated occurrences
of variables once before the first round in $\widetilde O(N^2)$ bit
operations. Even if tables were shared, the separate tables now have
at most $N^2$ coordinates in total. Hence GAC4~\cite{MM,BR} enforces
arc consistency in $\widetilde O(N^2)$ bit operations per peek.
If arc consistency succeeds, we apply Lemma~\ref{word-time}
for each of the at most $d$ primes $p\leq d$.
\end{proof}

\begin{proof}[Completion of the proof of Theorem~\ref{main}]
Put $n:=\sum_x|D_x|\leq N$.
Each nonfinal round deletes at least one value, giving at most
$n(n+1)/2$ peeks. Proposition~\ref{peek-time} yields
$\widetilde O(d^{O(d)}N^6)$ bit operations for decision.
Search makes at most $1+n$ such calls, each with at most one extra
unary constraint per variable and thus of length $\widetilde O(N)$.
This gives $\widetilde O(d^{O(d)}N^7)$ for search. Both bounds
hold without the promise. Correctness follows from
Section~\ref{correct}.
\end{proof}

\Needspace{8\baselineskip}
\section{\texorpdfstring{Acknowledgements and AI declaration}{Acknowledgements and AI declaration}}
The author thanks Libor Barto for his inspiring presentation at a
POCOCOP workshop and Dima Zhuk for many conversations about CSPs. 
The FPT algorithm presented here was found in discussions of the author with various
models of ChatGPT and Claude, motivated by questions about reductions of infinite-domain CSPs 
to finite-domain CSPs (see, e.g.,~\cite{BG}).
Corollary~5.32 in Zhuk's paper~\cite{U}, posted on 23 December
2026, substantially simplified the correctness proof of the algorithm. 
The author revised and rewrote the entire document with the help of ChatGPT 6.3 Astra and Claude Opus 5.5, and takes full responsibility for the final document.

\end{document}